\documentclass[manuscript]{acmart}

\usepackage{booktabs}
\usepackage{tabularx}
\usepackage{graphicx}
\usepackage{array}
\usepackage{float}
\usepackage{siunitx}
\graphicspath{{imgs/}}

\AtBeginDocument{%
  }

\setcopyright{acmlicensed}
\copyrightyear{2026}
\acmYear{2026}
\acmDOI{XXXXXXX.XXXXXXX}

\acmConference[Conference acronym 'XX]{ACM Conference}{2026}{Woodstock, NY}
\acmISBN{978-1-4503-XXXX-X/26/06}
\begin{document}

\title{How is AI Relevant to My Future Career? Students’ Perceptions of AI Capabilities, Limitations, Ethics, and Human–AI Collaboration Across Career Fields}

\author{Kexin Bella Yang}
\affiliation{%
  \institution{Graduate School of Education, University of Pennsylvania}
  \city{Philadelphia}
  \state{Pennsylvania}
  \country{United States}
}
\email{kexiny@upenn.edu}

\author{Chun Ki Chuang}
\affiliation{%
  \institution{Faculty of Education, The University of Hong Kong}
  \city{Hong Kong}
  \country{Hong Kong}
}
\email{kimcck@connect.hku.hk}

\author{Carolyn P. Rosé}
\affiliation{%
  \institution{Language Technologies Institute, Carnegie Mellon University}
  \city{Pittsburgh}
  \state{Pennsylvania}
  \country{United States}
}
\email{cprose@cs.cmu.edu}

\author{Shiyan Jiang}
\affiliation{%
  \institution{Graduate School of Education, University of Pennsylvania}
  \city{Philadelphia}
  \state{Pennsylvania}
  \country{United States}
}
\email{jiang33@upenn.edu}

\begin{abstract}
How do young people see artificial intelligence (AI) fitting into their future careers? We examined surveys from 399 students in grades 7--12 at five U.S. schools before and after a two-hour lesson about AI. Students rated AI's connection to seven career fields and explained its role in fields that interested them. Ratings changed little overall, with the largest decrease in science, technology, engineering, and mathematics. Students' explanations showed different views of AI's appropriate role across career fields. Students considering Business and STEM careers generally saw broad roles and few limitations for AI, while those considering Healthcare, Arts, Trades, and public-facing fields drew clearer boundaries around patient care, creative authorship, hands-on work, and decisions affecting people. Across fields, students considered both what AI could contribute and what work should remain human. These findings suggest that AI literacy education should support students in critically evaluating AI's relevance to their intended future careers.

\end{abstract}



\begin{teaserfigure}
  \centering
  \includegraphics[width=\textwidth]{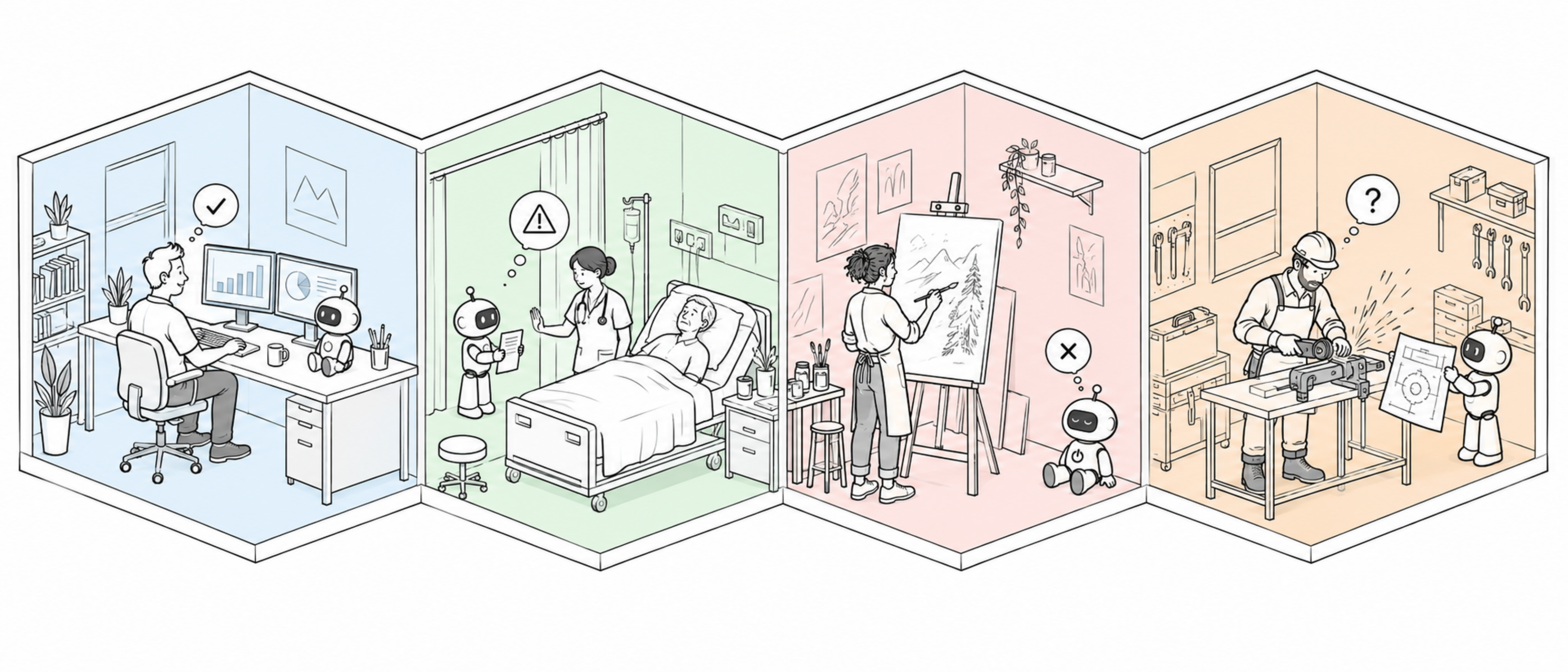}
  \caption{
  Illustrative tendencies in how students in grades 7--12 envisioned AI's role across career fields after completing a cross-disciplinary AI literacy module. Students tended to see broader uses for AI in Business and STEM, more selective roles alongside human care in Health, a stronger emphasis on human creativity in Arts, and AI as support for hands-on work.}
  \label{fig:teaser}
\end{teaserfigure}
\maketitle

\section{Introduction}

Artificial intelligence is increasingly present across industries, from healthcare diagnostics to creative content generation to supply chain optimization. As AI becomes embedded in more professions, educators face a pressing question: \textbf{how do young people understand AI's role in the careers they hope to pursue?} Students who will enter the workforce in the coming decade need not only technical knowledge of how AI works, but also the ability to evaluate where AI fits---and where it does not---within their chosen fields~\cite{Cheng2025,Martin2025}. Given this need, recent years have seen growing interest in AI literacy curricula designed for broad audiences rather than computer science students alone. A range of platforms and modules now introduce AI concepts through hands-on activities such as training text classifiers, exploring machine learning models, and evaluating algorithmic outputs~\cite{Horton2022,Xiao2026,Zhang2024}. These curricula aim to help students develop realistic understandings of what AI can and cannot do, and to prepare them to make informed decisions about AI in their personal and professional lives.

However, most research on AI literacy outcomes has focused on what students learn about AI, whether they can define key concepts, identify applications, or recognize ethical issues~\cite{Cheng2025,Zhang2023}. \textbf{Less is known about how students connect AI to their own futures: specifically, how they reason about AI's role in the career fields they personally care about}. This gap matters because students do not encounter AI as blank slates. What they already know, believe, and value about a profession shapes how they interpret new information~\cite{Martin2025}. A student considering nursing may filter AI through what they value most, such as empathy and patient care, while a student interested in business may prioritize efficiency and scalability. If AI literacy curricula are to serve diverse learners, we need to understand not only whether students see AI as relevant to various fields, but how they reason about that relevance: what they see AI as capable of, as its limits, and what role they believe AI should play alongside human professionals.

This paper examines how students in grades 7--12 perceived AI's relevance to their future careers before and after participating in a cross-disciplinary AI literacy module. Using a mixed-methods design, we investigate both the direction and magnitude of change in perceived AI--career connection (via Likert ratings across seven career fields) and the nature of students' reasoning about AI's appropriate role in the fields they care about (via coded open-ended responses). Our goal of the study is to investigate how students in grades 7--12 perceive AI's relevance and role in their future career interests, and how these perceptions change following a cross-disciplinary AI curriculum. Specifically, we ask two research questions: \textbf{RQ1}: How do students' perceived connections between AI and career fields vary across fields, and change following the curriculum? \textbf{RQ2}: How do students reason about AI's capabilities, limitations, and roles in their career fields of interest, and how does this reasoning vary across fields?

In summary, this paper makes three contributions: (1)~descriptive evidence that students interested in STEM showed a significant decline in perceived AI--career connection following the module, suggesting that the curriculum prompted students to reconsider their assumptions about AI rather than broadly reject it; (2)~qualitative evidence that students evaluated AI not in terms of its technical performance but based on what they knew, believed, and valued about their intended profession; and (3)~a field-by-field account of how the same AI capabilities were welcomed in some fields, bounded in others, and rejected in others, with implications for how AI literacy curricula should be tailored to students with different career-related knowledge and values.

\section{Related Work}

\subsection{What is AI literacy?}

Artificial intelligence (AI) literacy has increasingly been recognized as an essential competency for modern learners that extends beyond technical knowledge~\cite{Cheng2025,Chiu2024,Long2020}. Foundational frameworks define AI literacy as a set of competencies that enable individuals to critically evaluate AI technologies, communicate and collaborate effectively with AI systems, and use AI tools in everyday and workplace contexts~\cite{Long2020,Ng2021}. Rather than simply learning how AI systems work, AI literacy enables learners to understand AI applications, critically evaluate their societal impacts, collaborate effectively with AI systems, and engage with AI ethically and responsibly~\cite{Cheng2025,DiPaola2020}. Recent work further conceptualizes AI literacy as a multidimensional construct encompassing affective (e.g., motivation and self-efficacy), behavioral (e.g., engagement and collaboration), cognitive (e.g., understanding, applying, evaluating, and creating), and ethical competencies, ultimately empowering learners to apply AI proactively to solve real-world problems and promote human well-being~\cite{Cheng2025}. In professional contexts, AI literacy also involves understanding domain-specific applications, recognizing AI's limitations, and exercising appropriate human oversight. For example, research with engineering students highlights the need to evaluate AI outputs within disciplinary practice~\cite{Martin2025}.

Systematic reviews and curricular guidelines for K--12 AI literacy further support this multidimensional conceptualization. Casal-Otero et al.~\cite{CasalOtero2023} analyzed 179 documents and identified two broad approaches to K--12 AI literacy: learning experiences (hands-on engagement with AI tools) and theoretical perspectives (conceptual understanding of AI mechanisms). The national AI4K12 initiative organized K--12 competencies around five big ideas: perception, representation and reasoning, learning, natural interaction, and societal impact~\cite{Touretzky2019}. Chiu et al.~\cite{Chiu2024} similarly defined AI literacy and competency in K--12 as encompassing not only cognitive skills but also self-reflection and emotional dimensions, reinforcing the need for assessments that go beyond measuring what students know about AI to capture how they relate to it personally and envision human--machine entwinement in future practice~\cite{Markauskaite2022}. AI literacy prepares learners to participate effectively in AI-driven societies, remain competitive in future workplaces, and use AI responsibly to solve authentic problems~\cite{Cheng2025}. It plays an essential role in helping learners develop more realistic and sophisticated understandings of AI, recognizing both its capabilities and limitations while preparing them to make informed and responsible decisions about AI use.

Despite growing international attention to AI literacy (e.g., national AI strategies, new K--12 standards), several important challenges remain. Although many countries have adopted national AI strategies recognizing AI literacy as a key competency, AI literacy development remains uneven across educational settings~\cite{Cheng2025}. AI education opportunities remain fragmented, varying substantially across schools and institutions and contributing to differences in students’ AI familiarity, confidence, and preparedness~\cite{Martin2025}. There are structural inequities in who has access to AI education. Without intentional inclusive design, AI education risks reproducing existing disparities in representation and opportunity~\cite{Evans2024,Huang2026,Song2024,Vakil2018}. More over, existing research has also focused primarily on cognitive and ethical learning outcomes, with less attention to how students understand AI’s capabilities, limitations, ethical considerations, and possibilities for human–AI collaboration. \textbf{Importantly, these understandings are often examined as general AI literacy outcomes, with limited attention to how students may perceive AI differently across disciplinary and career contexts.} This leaves an important gap in understanding whether—and how—students’ conceptions of AI vary depending on the kinds of work and professional practices in which they imagine AI being used~\cite{Cheng2025}.

\subsection{AI Literacy Education and Learning Environments}

AI literacy education has expanded beyond traditional approaches that primarily emphasize technical concepts, programming skills, and predefined computational tasks. Recent work conceptualizes AI literacy more broadly, incorporating not only knowledge of how AI works but also authentic problem solving, collaboration, reflection, ethical reasoning, and human-centered applications~\cite{Cheng2025}. \textbf{This broader perspective positions AI literacy not simply as learning to build or use AI, but as developing the capacity to understand, evaluate, and make informed decisions about AI in contexts that matter to learners.}

Consistent with this shift, AI literacy curricula increasingly emphasize hands-on and contextualized learning experiences. Project-based activities, authentic cases, and domain-specific applications can help students connect abstract AI concepts to real-world problems and practices~\cite{Martin2025}. Researchers have further advocated for customizable learning experiences that allow students to investigate AI applications aligned with their disciplinary interests and career aspirations while considering issues such as bias, privacy, transparency, regulation, and responsible AI use~\cite{Martin2025}. These approaches suggest that meaningful AI literacy development involves not only understanding what AI can do, but also reasoning about when, where, and for what purposes it should be used.

A growing ecosystem of learning tools has made AI learning more accessible to K--12 students without requiring advanced programming skills. Platforms such as ML4Kids~\cite{Kahn2021}, Cognimates, and Teachable Machine~\cite{Carney2020} allow young learners to engage with machine learning through accessible interfaces and hands-on activities, including training, testing, and evaluating classification models without requiring programming. Research has also begun to examine how AI literacy experiences can be integrated into authentic classroom instruction. Zhang et al.~\cite{Zhang2024} evaluated a teacher-led AI literacy curriculum in K--12 classrooms and reported student learning gains from structured instruction delivered by classroom teachers. More recently, Xiao et al.~\cite{Xiao2026} developed an LLM-based module in which students in grades 7--12 practiced prompting through scenario-based activities, extending AI literacy education to students' interactions with generative AI.

\textbf{Despite this growing emphasis on authentic and domain-relevant AI learning, we still know comparatively little about how students understand AI when they situate it within different domains of work.} Existing research has largely examined outcomes such as conceptual knowledge, attitudes, ethical awareness, or learning gains across AI literacy interventions. Less attention has been paid to whether students perceive AI's capabilities, limitations, and appropriate roles differently across career fields, or how they reason about the respective contributions of humans and AI within those contexts. This gap becomes increasingly important as AI literacy education seeks to connect learning with students' disciplinary interests, future careers, and real-world applications.
\subsection{Students' Perspectives on AI Across Career Contexts}

Existing research suggests that students' perspectives on AI become more nuanced with learning and experience. Prior to instruction, students often hold simplified conceptions of AI, associating it primarily with robots or human-like intelligence rather than its computational mechanisms or societal implications~\cite{Zhang2023}. Following instruction, students become better able to articulate what AI can and cannot do, recognize concerns such as algorithmic bias and misinformation, and identify AI's relevance to future careers while often maintaining positive interest in learning about it~\cite{Zhang2023}. Similar patterns appear beyond K--12 settings: recent engineering graduates recognized AI's growing workplace relevance but often struggled to connect it to their own disciplinary practice, while those with hands-on experience articulated more concrete understandings of both AI's capabilities and its limitations~\cite{Martin2025}. Together, these findings suggest that students' perspectives toward AI are neither uniformly positive nor negative, but develop as they learn to weigh what AI can contribute against where its use may be limited or require human judgment.

\textbf{Yet students' judgments about AI may also depend on the professional contexts in which they imagine it being used.} Research on vocational development suggests that adolescents develop career interests and expectations in relation to domain-specific experiences, task values, and perceptions of particular fields~\cite{Holland1997,Lent1994,Super1990,Wang2013}. Technology acceptance research similarly indicates that perceived usefulness depends partly on how well a technology fits the practices and demands of a particular context~\cite{Venkatesh2003}. From this perspective, the same AI capability may be interpreted differently depending on what students believe matters in a field: efficiency and automation may appear valuable for some forms of work, whereas human judgment, interpersonal interaction, or creative authorship may make the appropriate role of AI more contested in others. Thus, understanding students' AI perspectives requires examining not only what they believe AI can or cannot do, but also how those beliefs are situated within their understandings of particular forms of work.

Existing AI education research, however, has largely examined students' AI knowledge, attitudes, and ethical awareness as general learning outcomes~\cite{Zhang2023,Cheng2025}. Although prior work shows that students increasingly recognize AI's career relevance~\cite{Zhang2023,Martin2025}, \textbf{we know much less about whether students conceptualize AI differently across career fields, what capabilities and limitations become salient in different fields, and where they locate the boundaries between AI and human roles.} Addressing this gap can reveal how students' emerging AI literacy intersects with their understandings of work and provide a more context-sensitive account of how young people envision AI's place in their future careers.
\section{Methods}
This study was reviewed and approved by our institution's Institutional Review Board (IRB). All study procedures, including participant recruitment and consent, were conducted in accordance with the approved protocol. Student data were de-identified prior to analysis, and participant IDs are used when reporting qualitative responses.

\subsection{Participants and Demographics}

An initial dataset of approximately 450 responses was collected across five schools in five U.S. states. Following deduplication by primary user ID and removal of records lacking usable survey responses, the final analytic sample comprised $N = 399$ students in grades 7 through 12. Demographic information was collected on the broader recruited pool prior to data cleaning ($N = 452$). Among respondents who reported grade levels ($n = 421$), the majority were in high school: grade~7 ($n = 59$, 14.0\%), grade~8 ($n = 1$, 0.2\%), grade~9 ($n = 57$, 13.5\%), grade~10 ($n = 107$, 25.4\%), grade~11 ($n = 117$, 27.8\%), and grade~12 ($n = 79$, 18.8\%), with 31 students not reporting a grade. Among those reporting gender ($n = 416$), respondents included 214 males (51.4\%), 201 females (48.3\%), and one non-binary student (0.2\%), with 36 not responding. The sample was racially diverse ($n = 440$ reporting): Black or African American students comprised the largest group ($n = 242$, 55.0\%), followed by students identifying as other or multiracial ($n = 130$, 29.5\%) and White students ($n = 68$, 15.5\%). Over half of students ($n = 247$, 56.1\%) reported plans to attend a four-year college, with smaller proportions planning two-year college (14.1\%), immediate employment (10.0\%), or military service (6.1\%). Across the two implementation years, 15 teachers facilitated the curriculum.

\subsection{AI Learning Platform and Curriculum}

\begin{figure}[t]
  \centering
  \includegraphics[width=\linewidth]{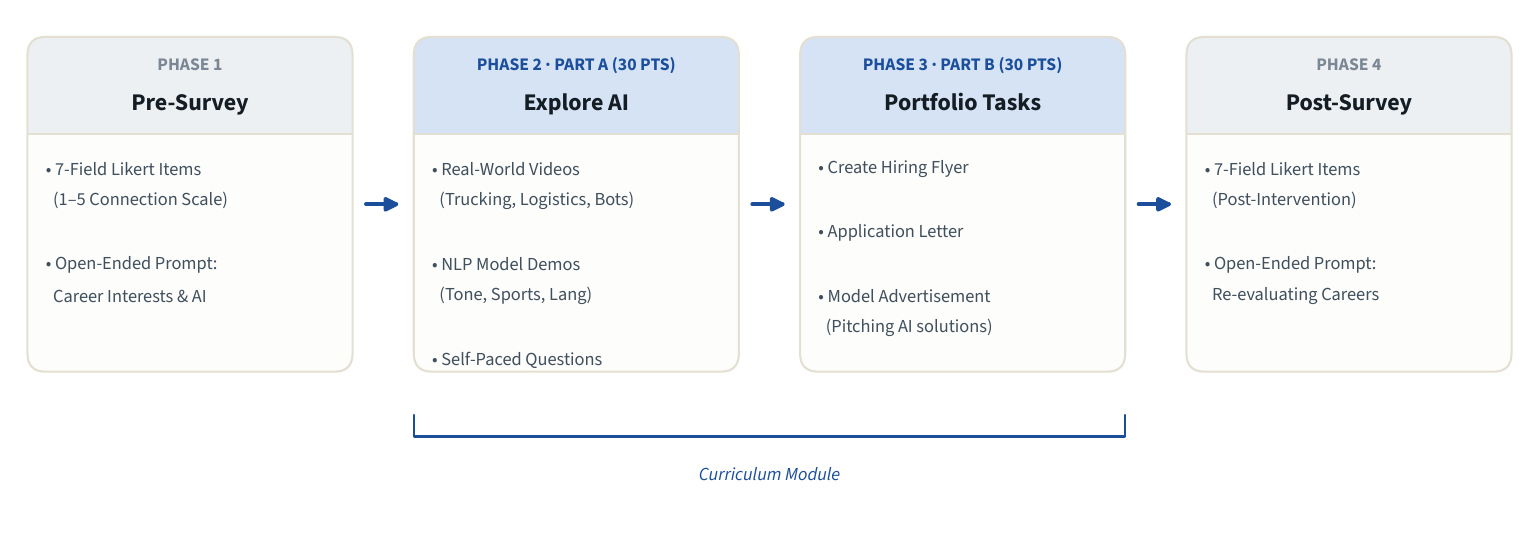}
  \caption{Overview of the introductory AI curriculum and student learning activities.}
  \label{fig:curriculum_flow}
\end{figure}

The study used an anonymized web-based machine learning and text mining platform designed for students in grades 6--12. The platform enables students to train, test, and evaluate text classification models using unstructured text data without writing code. Its interdisciplinary curriculum centers on natural language processing (NLP) and text classification, drawing on students' linguistic, cultural, and disciplinary knowledge as resources for learning AI. The study focused on a self-paced introductory AI literacy module of approximately two hours (Figure~\ref{fig:curriculum_flow}). \textbf{Students viewed examples of AI addressing real-world problems, explored text classification demonstrations, and completed portfolio tasks that applied and communicated what they had learned. Across these activities, students engaged with core machine learning concepts including features, weights, training, accuracy, and model evaluation.} The module used a 60-point self-grading system, divided evenly between content questions and portfolio tasks. Students could choose which activities to complete as long as they accumulated sufficient points. Teachers had flexibility to adapt the module, with implementation varying between Year~2 and Year~3 in the degree of curriculum structure and student choice.

\subsection{Measures and Procedure}

We employed an explanatory sequential mixed-methods design~\cite{Creswell2018} to examine students' perceptions of AI in career contexts. Students completed pre- and post-surveys surrounding their participation in the curriculum as part of their regular coursework. The surveys combined Likert-scale and open-ended measures to capture two complementary aspects of students' perceptions: the \textit{strength of perceived AI--career connections} and the \textit{nature of their reasoning about AI} within career fields. The study focused on perceived relevance and reasoning rather than technical AI learning outcomes. \textbf{For the Likert measure}, students rated how connected they believed AI was to each of seven career fields---STEM, Business, Health, Public and Social Services, Social Sciences, Trades, and Arts and Humanities---on a 5-point scale from 1 (``Definitely not connected'') to 5 (``Definitely connected''). The seven career fields were predetermined by the research team. \textbf{The open-ended prompt} asked students to identify the fields that most interested them and explain how, or whether, AI was connected to those fields. These responses provided insight into how students understood AI's capabilities, limitations, ethical considerations, and human--AI roles within career contexts.

\subsection{Data Analysis}

Following the explanatory sequential design, we first analyzed the Likert-scale responses to identify pre--post patterns in students' perceived AI--career connections across the seven fields. We then analyzed the open-ended responses to examine how students reasoned about AI within career fields and to provide context for the quantitative patterns.

\subsubsection{Quantitative Analysis}

We retained students who completed both the pre- and post-surveys. Paired Likert samples ranged from 229 to 233 across career fields because of item-level missingness; students who skipped an individual item were excluded only from that item's analysis. We compared pre- and post-survey ratings across all seven career fields using paired-samples $t$-tests with Holm--Bonferroni correction to control the family-wise error rate across multiple comparisons. We report Cohen's $d_{av}$ effect sizes and 95\% confidence intervals for mean difference scores. Given the use of unvalidated measures and variation in implementation across sites and years, we interpret these analyses as descriptive patterns rather than confirmatory evidence.

\subsubsection{Qualitative Analysis}
\begin{table}[htbp]
\centering
\small
\caption{Qualitative coding dimensions applied to open-ended responses.}
\label{tab:coding}
\begin{tabularx}{\linewidth}{@{}
  >{\raggedright\arraybackslash}p{0.155\linewidth}
  >{\raggedright\arraybackslash}X
  >{\raggedright\arraybackslash}X @{}}
\toprule
\textbf{Dimension} & \textbf{Definition} & \textbf{Example} \\
\midrule
Capability & Something AI can do or is used for in a given field
  & ``AI is definitely used in business to generate profits and see goals, also used to create images.'' (S2) \\
\addlinespace
Limitation & Something AI cannot do, does poorly, or should not be trusted to do
  & ``AI isn't perfect and in fields where we need precise analytics, AI does not fit.'' (S41) \\
\addlinespace
Attitudinal / ethical stance & A value judgment about what AI should or should not do in a field
  & ``There shouldn't be any AI in arts or humanities, art is a form of expression based on thought, experiences, and feelings.'' (S9) \\
\addlinespace
Human--AI & Language describing or implying distinct, & ``AI could handle data entry, customer service \\
collaboration & complementary roles for both AI and human & inquiries, and scheduling, freeing up employees \\
 & professionals working together. & for more strategic work.'' (S91) \\
\bottomrule
\end{tabularx}
\end{table}
We analyzed all open-ended responses containing usable text and followed content analysis procedures~\cite{Saldana2021} to code each response across four dimensions of students' reasoning about AI: \textit{AI capabilities}, \textit{AI limitations}, \textit{ethical considerations}, and \textit{human--AI collaboration} (Table~\ref{tab:coding}). Each dimension was coded as present (1) or absent (0), and responses could receive multiple codes. Two researchers with experience in HCI and AI in Education (AIED) conducted the qualitative coding, with more than seven and three years of relevant research experience, respectively. They independently coded a subset of responses and compared their coding, achieving over 85\% agreement~\cite{Krippendorff2004}. Disagreements were discussed to resolve discrepancies and establish a shared interpretation of the coding scheme. The agreed-upon scheme was then applied to the full dataset, with ambiguous cases discussed as needed.

Following cross-case thematic matrix approaches~\cite{Miles2014}, we examined the distribution and content of the codes across career fields and timepoints. For students with usable responses at both timepoints, we also compared their pre- and post-survey responses to characterize changes in reasoning. Finally, we interpreted these qualitative patterns alongside the Likert-scale results to examine how changes in perceived AI--career connections related to changes in the nature of students' reasoning.

Code percentages were calculated separately for all usable pre- and post-survey responses. Because these were not fully matched samples, differences describe the responses collected at each timepoint rather than changes within individual students.

\section{Results}

\subsection{Quantitative Descriptive Results}
\begin{table}[htbp]
\centering
\small
\caption{Perceived AI--career connection before and after the module.}
\label{tab:prepost}
\begin{tabular*}{\linewidth}{@{\extracolsep{\fill}}
  l
  S[table-format=3.0]
  S[table-format=1.2] S[table-format=1.2]
  S[table-format=1.2] S[table-format=1.2]
  S[table-format=+1.2] @{}}
\toprule
 & & \multicolumn{2}{c}{Pre-module} & \multicolumn{2}{c}{Post-module} & \\
\cmidrule(lr){3-4} \cmidrule(lr){5-6}
{Field} & {$N$} & {$M$} & {$SD$} & {$M$} & {$SD$} & {$\Delta$} \\
\midrule
STEM            & 233 & 4.24 & 0.95 & 3.96 & 1.11 & -0.27 \\
Business        & 233 & 3.84 & 0.95 & 3.65 & 1.06 & -0.18 \\
Public/Social   & 231 & 3.44 & 0.99 & 3.31 & 1.02 & -0.13 \\
Arts            & 232 & 3.26 & 0.98 & 3.16 & 1.00 & -0.10 \\
Trades          & 232 & 3.40 & 0.95 & 3.31 & 1.07 & -0.09 \\
Social Sciences & 229 & 3.42 & 0.87 & 3.35 & 1.00 & -0.07 \\
Health          & 232 & 3.49 & 1.09 & 3.52 & 1.08 & +0.03 \\
\bottomrule
\end{tabular*}
\end{table}

\begin{figure}[t]
  \centering
  \includegraphics[width=0.88\linewidth]{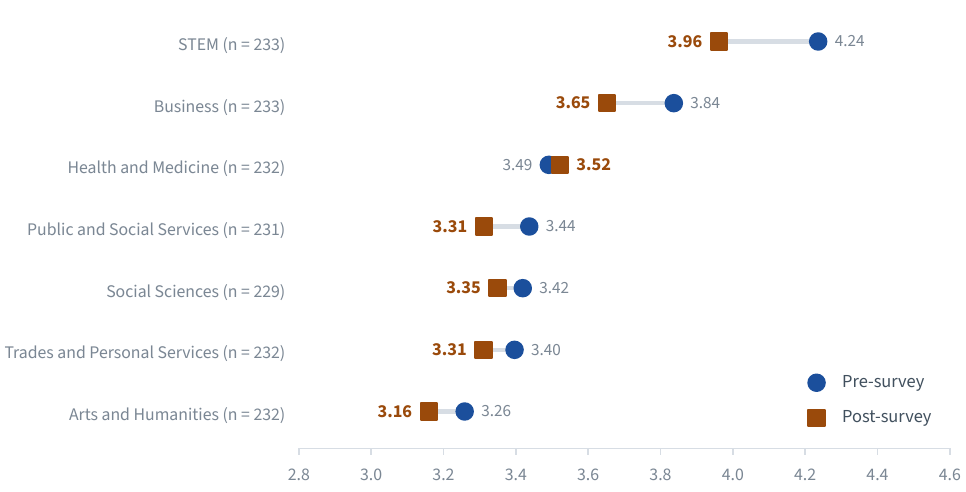}
  \caption{Mean perceived AI--career connection before (circle) and after (square) the module, computed as paired means for students who completed both surveys. Six of the seven fields showed post-survey means at or below pre-survey means, with Health remaining essentially unchanged (+0.03). STEM showed the largest decline (-0.27 points).}
  \Description{Line graph comparing pre-survey and post-survey perceived AI-career connection across seven career fields.}
  \label{fig:relevance_change}
\end{figure}

\textbf{For research question 1 on students' perceived AI relevance prior to curriculum}, we found that students rated some fields as more AI-connected than others before modules. On a 5-point scale from ``Definitely not connected'' (1) to ``Definitely connected'' (5), STEM ranked highest at a pre-survey paired mean of 4.24 ($SD = 0.95$), followed by Business at 3.84 ($SD = 0.95$). The remaining five fields clustered between 3.26 and 3.49: Health at 3.49 ($SD = 1.09$), Public and Social Services at 3.44 ($SD = 0.99$), Social Sciences at 3.42 ($SD = 0.87$), Trades at 3.40 ($SD = 0.95$), and Arts and Humanities at 3.26 ($SD = 0.98$). Table~\ref{tab:prepost} summarizes the pre- and post-survey means for all seven fields. \textbf{For RQ1 on changes in students' perceived AI relevance after the curriculum}, we found that the general ranking and patterns of AI relevance across different career fields remained the same (see Figure~\ref{fig:relevance_change}). However, we found \textbf{students' ratings of AI's connection to STEM showed a statistically significant decline in perceived AI relevance to STEM after the curriculum modules ($-0.27$, $p < .001$)}. The remaining six fields did not change significantly: Business ($-0.18$), Public and Social Services ($-0.13$), Arts and Humanities ($-0.10$), Trades ($-0.09$), Social Sciences ($-0.07$), and Health ($+0.03$). For STEM, the share of students selecting ``Definitely connected'' fell from 51.7\% to 34.4\%, moving primarily into ``Probably connected'' (from 28.7\% to 32.5\%) and ``Unsure'' (from 13.4\% to 20.6\%). \textbf{This shows students moved away from certainty, not toward rejection of AI's relevance in STEM}. Pre--post correlations were low across all fields ($r = 0.17$--$0.32$), indicating that individual students shifted in different directions rather than everyone moving uniformly downward. Figure~\ref{fig:relevance_change} summarizes these patterns.

\subsection{Distribution of Qualitative Codes (AI's Capabilities, Limitation, Ethical Consideration, Human-AI Collaboration)}

We coded 292 open-ended responses at pre-survey and 184 at post-survey based on the coding scheme in Table ~\ref{tab:coding}.  Capability statements were the most frequent code at both timepoints (67.5\% pre, 70.1\% post). Limitation statements showed a small decrease (31.5\% to 28.8\%). Attitude and ethical-stance statements rose slightly (16.1\% to 18.5\%). None of these shifts were large in magnitude. The distribution of codes varied across fields. In Table~\ref{tab:code_distribution}, we report the percentage of responses containing each code at each timepoint. 
\begin{table}[htbp]
\centering
\small
\setlength{\tabcolsep}{5pt}
\caption{Overall Distribution of Codes Across Pre- and Post-Surveys ($N_{\text{pre}} = 292, N_{\text{post}} = 184$)}
\label{tab:code_distribution}
\begin{tabular}{l ccc}
\toprule
\textbf{Code} & \textbf{\shortstack{Pre-survey\\(\%)}} & \textbf{\shortstack{Post-survey\\(\%)}} & \textbf{Change} \\
\midrule
Capability                & 67.5\% (197/292) & 70.1\% (129/184) & $+2.6\%$ \\
Limitation                & 31.5\% (92/292)  & 28.8\% (53/184)  & $-2.7\%$ \\
Attitude / Ethical stance & 16.1\% (47/292)  & 18.5\% (34/184)  & $+2.4\%$ \\
Human--AI Collaboration   & 35.3\% (103/292) & 22.8\% (42/184)  & $-12.5\%$ \\
\bottomrule
\end{tabular}
\end{table}
Business- and STEM-interested students produced the highest proportion of capability statements (75.4\% and 73.7\%). Trades- and Social Sciences-interested students produced the highest proportions of limitation statements (43.3\% and 53.8\%) and attitude/ethical-stance statements (30.0\% and 23.1\%). Health-interested students mentioned both what AI can do and what it cannot in roughly equal measure. Table~\ref{tab:field_codes} reports the breakdown by career field at post-survey. The following sections report the qualitative findings for each field in detail, examining what students said about AI's capabilities, limitations, and appropriate role within their intended professions.
\begin{table*}[t]
  \caption{Distribution of Codes by Career Field (Post-Survey)}
  \label{tab:field_codes}
  \begin{tabular}{lccccc}
    \toprule
    Field & Capability (\%) & Limitation (\%) & Attitude/Ethics (\%) & Human--AI Collab (\%) & $n$ \\
    \midrule
    Business                & 75.4 & 26.2 & 14.8 & 21.3 & 61 \\
    STEM                    & 73.7 & 21.1 & 12.3 & 21.1 & 57 \\
    Health & 73.5 & 33.8 & 20.6 & 23.5 & 68 \\
    Arts                    & 65.0 & 42.5 & 27.5 & 25.0 & 40 \\
    Public/Social Services* & 52.0 & 48.0 & 32.0 & 24.0 & 25 \\
    Trades*                 & 50.0 & 43.3 & 30.0 & 20.0 & 30 \\
    Social Sciences*        & 46.2 & 53.8 & 23.1 & 15.4 & 13 \\
    \bottomrule
  \end{tabular}
  \vspace{1ex}
  
  \raggedright \small \textit{Note.} Respondents who selected multiple fields appear in each applicable category. Responses could receive multiple codes. Asterisks (*) denote fields with $n \le 30$.
\end{table*}

\subsection{Qualitative Findings on Students' Perceived AI Roles by Career Field}

\subsubsection{Health and Medicine}

\paragraph{AI Capabilities in Healthcare} Students understood AI's capabilities in health and medicine through specific ways it could help professionals detect disease, interpret medical information, and carry out clinical work. S243, for example, described AI analyzing \textit{``vast datasets to identify patterns for predicting disease risk,''} allowing diseases to be detected earlier. Students also envisioned AI supporting \textit{``patient monitoring and diagnosis''} and providing \textit{``evidence-based recommendations''} (S236). Students identified AI in particular medical tools and practices, including analyzing medical images, personalizing treatment, assisting robotic surgery, supporting prosthetics and ultrasound technologies, and accelerating drug discovery. Some situated AI within the everyday work of particular specialists: S109, for instance, described dermatologists using AI to \textit{``search for drugs or conditions a patient might need/have.''} Others described in general AI as something that \textit{``could tell us things''} and \textit{``can help us''} (S49). Across these responses, students ranged from a general sense that AI could assist healthcare, to concrete accounts of \textbf{AI predicting disease risk, interpreting patient information, supporting particular specialists, and contributing to medical technologies and treatments}.

\paragraph{AI Limitations in Healthcare} Students drew boundaries around parts of healthcare that required physically treating patients, responding to their emotions, or making consequential judgments about their care. In emergency medicine, S41 described EMT work as \textit{``very hands on''} and doubted having to \textit{``ask an AI questions I should already know,''} considering direct patient care as responsibilities of the professional. Students also consider one of AI's limitations in healthcare is having emotionally difficult interactions with patients. S356 argued that AI \textit{``has no emotions so it has no clue how to break bad news,''} while S161 emphasized that healthcare requires \textit{``human empathy and skill.''} Students also worried about relying on AI when an incorrect output could affect a patient's health. \textbf{Thus, students see limitations in AI's ability to physically care for a patient, communicate difficult news, and make judgments where an error could have serious consequences.}

\paragraph{Ethics of AI in Healthcare} Students' ethical judgments focused especially on what could happen to patients when AI-generated information was used in consequential medical decisions. S264 rejected AI use in nursing because \textit{``people's life could be in danger,''} directly connecting the use of AI to possible harm to a patient. Other students accepted AI-supported medical decisions only when a healthcare professional remained responsible for checking its output. S392, for example, acknowledged the potential of AI-assisted diagnostics but argued that such systems required \textit{``validation and human oversight to ensure reliable and ethical use.''} For ethical considerations of AI use in healthcare, these students asked \textbf{whether its outputs could be trusted when a patient's health was at stake and whether a human professional would remain responsible for checking them}.

\paragraph{Human--AI Complementarity in Healthcare} Students envisioned human--AI collaboration through a division of clinical work in which \textbf{AI processed information or reduced routine workload while healthcare professionals remained responsible for patient interaction and complex care}. This division was particularly concrete in S343's account of nursing: AI could take on supporting clinical tasks, \textit{``thereby freeing nurses to focus on the essential human aspects of patient interaction and complex care.''} Other students similarly described AI as a \textit{``clinical support tool rather than a replacement for human expertise''} (S423) and as technology intended to \textit{``augment human expertise''} (S437). In these accounts, students did not imagine AI replacing the nurse or clinician; they imagined it taking on information-intensive or routine supporting work so that professionals could spend their attention on interacting with patients, interpreting their situations, and providing complex care.

\paragraph{Changes in Students' Understandings of AI in Healthcare} As shown in Figure~\ref{fig:radar_health_arts}(a), students interested in Health most frequently expressed capability codes at post-survey (73.5\%), but also noted limitation (33.8\%) and ethical concerns (20.6\%) at higher rates than those in Business or STEM. This mixed pattern is reflected in the pre--post comparisons, which showed that students moved from general impressions to naming both specific clinical applications and specific boundaries around AI use. S243 initially argued that AI and health were \textit{``not connected because AI can't know [if] a person\dots is sick,''} but later identified robotic surgery as a concrete way AI could be used in hospitals. S220 initially stated only that \textit{``for Health and Medicine, you have to go to school for it,''} but later described AI helping \textit{``speed up finding new medicines and materials.''} Other students developed more bounded accounts of AI use. S11 continued to emphasize the human side of healthcare but identified \textit{``notes and charts''} as work AI could assist with, while S347 moved beyond describing what AI could do to raise concerns about \textit{``bias and the interpretation of data''} and the need for \textit{``human oversight.''} The changes were therefore visible in the medical situations students could now describe: AI could contribute to robotic surgery, accelerate the search for new medicines, or assist with notes and charts, while the interpretation of potentially biased information and responsibility for patient care remained with people.

\subsubsection{Arts and Humanities}

\paragraph{AI Capabilities in Arts} Students understood AI's capabilities in the arts through specific things it could help people create or modify, from images and song lyrics to photographs, posters, and film effects. S361, for example, described AI as able to \textit{``generate artsy imagery, musical lyrics and more,''} allowing people who wanted to make art but \textit{``don't know how''} to produce creative content. Students also imagined AI entering existing artistic workflows rather than generating an entire work from scratch, such as editing photographs, suggesting designs, and enhancing visual effects. In film, S96 described AI being used to \textit{``generate posters or sound design and effects,''} viewing these tools as an \textit{``opportunity to expand and innovate in the field.''} Across these examples, students imagined AI helping someone make an image without knowing how to draw, develop lyrics or design ideas, alter a photograph, or produce particular elements of a film. \textbf{Students see AI as capable of opening creative work to people with fewer artistic skills and of adding new tools to existing creative practices.}

\paragraph{AI Limitations in Arts} \textbf{Students drew a boundary between producing something that looks or sounds like art and experiencing the feelings, imagination, and personal experiences from which they believed human art is created}. S230 questioned whether an AI-generated work should count as art because \textit{``art is made by people feelings but AI has no feelings.''} S98 similarly argued that AI \textit{``cannot stress or imagine in a way a human can,''} and therefore could not \textit{``create art in the way a human could.''} These responses did not deny that AI could generate an image, song, or other creative artifact; instead, students questioned whether generating the artifact reproduced what happens when a person turns an emotion, imagined idea, or lived experience into a creative work. 

\paragraph{Ethics of AI in Arts} Students' ethical concerns focused on \textbf{what happens to human artists when AI can produce paintings, images, music, or films that might otherwise have been created by people}. S9 rejected AI's involvement in art altogether, arguing that \textit{``there shouldn't be any AI in arts or humanities''} because art expresses human \textit{``thought, experiences, and feelings.''} S306 focused more directly on creative labor, describing AI-generated paintings and movies as \textit{``taking jobs away from people in those fields.''} The student was particularly concerned that AI-generated work was becoming difficult to distinguish from work made by people while artists lacked adequate protections. Thus, students' concerns were not only about whether an AI-generated painting or movie counted as authentic art, but also about whether producing such work with AI could replace paid creative work or make it harder to recognize and protect the people who actually created art.

\paragraph{Human--AI Collaboration in Arts} Students envisioned human--AI collaboration through using AI to help someone make creative work while preserving a distinction between receiving AI assistance and claiming AI-generated work as one's own. S96 provided a particularly concrete example: AI could allow people who lacked artistic skills to create images or other content for their own use. However, the student drew a boundary when someone passed AI-generated images \textit{``off as their own,''} arguing that doing so could \textit{``discredit artists who actually put in the work and efforts.''} 

\begin{figure}[htbp]
  \centering
  \begin{tabular}{cc}
    \includegraphics[width=0.45\linewidth]{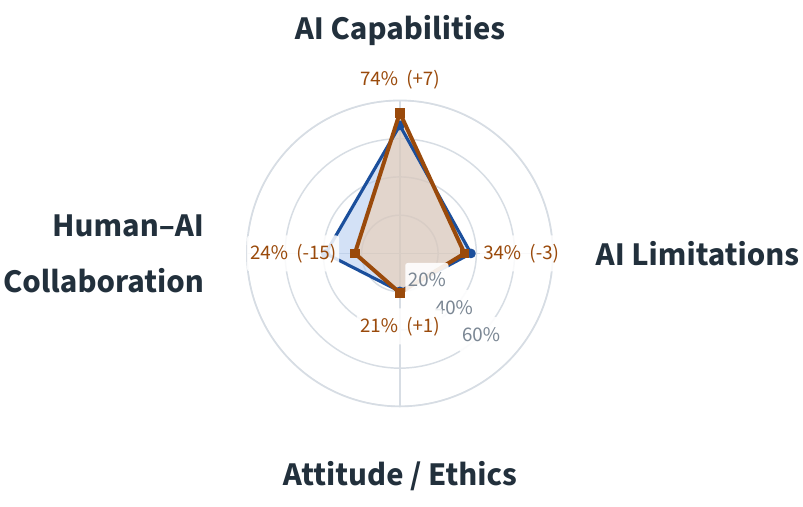} &
    \includegraphics[width=0.45\linewidth]{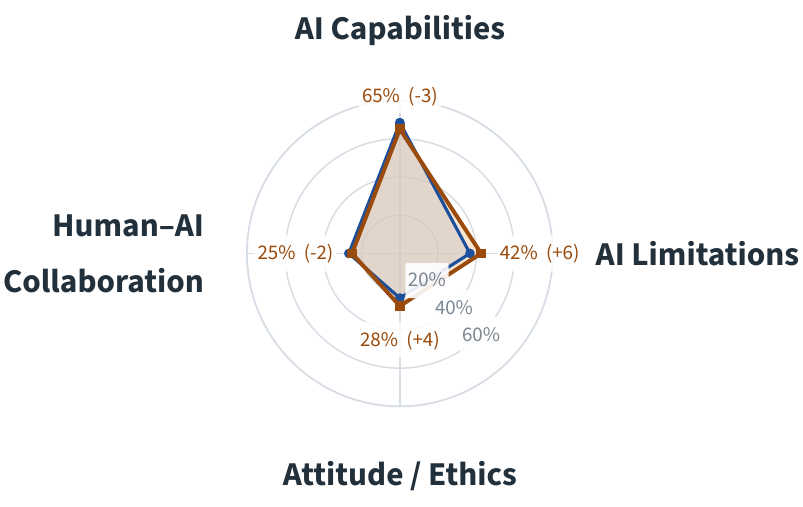} \\
    \small (a) Health \& Medicine ($n_{\text{pre}} = 121$, $n_{\text{post}} = 68$) &
    \small (b) Arts \& Humanities ($n_{\text{pre}} = 60$, $n_{\text{post}} = 40$) \\
  \end{tabular}
  \caption{Pre- and post-survey qualitative code profiles for Health \& Medicine and Arts \& Humanities. Blue lines with circular markers represent pre-survey responses; orange lines with square markers represent post-survey responses. Each spoke plots the percentage of responses mentioning that dimension (0--80\%). Axes are scaled identically across all radar panels in this paper.}
  \label{fig:radar_health_arts}
\end{figure}

\paragraph{Changes in Students' Understandings of AI in Arts} As shown in Figure~\ref{fig:radar_health_arts}(b), students interested in Arts and Humanities more frequently sees limitation (42.5\%) and ethical position codes (27.5\%) than most other fields. This pattern is consistent with the pre--post comparisons, which showed that students identified more specific uses of AI in creative work (e.g., photo editing, design ideas) while also raising more specific concerns about authenticity and the impact on human artists. S230 initially focused on what AI lacked, arguing that art came from human feelings that AI did not possess. Later, however, the student may have broaden their perspectives, identifying concrete roles for AI in photography and design, including editing photographs, generating design ideas, and enhancing visual elements. Some students see more nuanced difference of AI use in art. For example, S96 initially emphasized how AI could make creative production possible for people without traditional artistic skills, but later distinguished using AI as a creative aid from passing AI-generated images \textit{``off as their own,''} which could \textit{``discredit artists who actually put in the work and efforts.''} 

\subsubsection{Business}

\paragraph{AI Capabilities in Business} Students primarily see AI's capabilities in business as supporting activities across the business workflow, from developing a business idea to managing day-to-day operations and interpreting business data. Students described AI entering information, scheduling activities, answering customer inquiries, processing orders, organizing data, and tracking financial information. For example, AI could \textit{``type, gather, and organize data faster than most humans''} (S133). Students also identified more analytical uses, including \textit{``data analysis for better decision-making,''} customer-service chatbots, and supply-chain optimization (S131). Other students envisioned AI analyzing customer reviews, identifying investment patterns, forecasting trends, and assessing how different factors might affect a business. Students further imagined AI supporting the creation of a business itself. AI could \textit{``basically help you build a business''} (S20), from coming up with its name and designing a logo to helping someone learn how to run it. Others described using AI to generate ideas for new products and services, create flyers and marketing materials, and advise on business ideas. \textbf{Students envisioned AI to be capable of operating across concrete stages of business activity---from creating a brand, brainstorming ideas and activities, analyzing and interpreting market information, and informing business decisions.}

\paragraph{AI Limitations in Business} \textbf{Compared with their detailed accounts of AI's capabilities, students articulated relatively few inherent limitations on what AI could do in business.} Some students questioned whether AI was necessary for managing a business at all. One student argued that \textit{``most business people don't need artificial intelligence to manage their business,''} while still seeing a narrower role for AI in offering an \textit{``advanced opinion''} on a business proposal or written material (S51). Thus, the boundary students drew around AI in business \textbf{concerned its necessity more than a specific inability} to perform particular business tasks.

\paragraph{Ethics of AI in Business} \textbf{Students articulated relatively few specific ethical concerns about AI in business, with data privacy emerging as one concrete concern.} Some emphasized its practical value, arguing that AI could help them work \textit{``more efficiently and should be used more''} (S198), while others rejected its use altogether: \textit{``I won't use AI''} (S409). Only a small number of responses identified more concrete concerns. One student recognized AI's potential to automate tasks and support business decisions while also pointing to \textit{``ethical considerations, data privacy, and the need for a skilled workforce''} (S157). 

\paragraph{Human--AI Collaboration in Business} Students commonly envisioned human--AI collaboration in business as \textbf{AI took over routine or data-intensive work while people retained responsibility for higher-level business planning and strategy}. For example, AI could handle \textit{``data entry, customer service inquiries, and scheduling,''} thereby \textit{``freeing up employees for more strategic work''} (S91). Students imagined similar arrangements for business owners, such as using AI to plan and schedule activities and turn customer reviews into sentiment information (S99). Others envisioned using AI to track money, organize business information, and anticipate how changes might affect a company. Delegating concrete administrative and analytical tasks to AI, may allow people to concentrate on managing, planning, and making strategic choices.

\paragraph{Changes in Students' Understandings of AI in Business} As shown in Figure~\ref{fig:radar_business_stem}(a), students who intended to pursue Business in the future had the highest rate of capability statements (75.4\%) among all fields, and one of the lowest rates of ethical concerns (14.8\%). Pre--post comparisons of the open-ended responses suggest that students shifted from questioning whether AI was necessary in business toward identifying specific tasks---such as tracking finances, analyzing customer sentiment, and forecasting trends---where AI could support everyday business work. One student initially argued that \textit{``most business people don't need artificial intelligence to manage their business,''} recognizing only a limited role for AI in commenting on a proposal or written material. In the post-response, the same student described AI and business as \textit{``very connected''} and envisioned business owners using it to plan and schedule activities and create sentiment charts from customer reviews (S51). Similarly, another student initially described AI as having only \textit{``a little connection''} to business through marketing and economics, but later described business professionals using AI to \textit{``track money,''} work with algorithms, and examine how different factors could affect their business (S204). These shifts suggest movement from broad judgments about whether AI was relevant to business toward more situated understandings of what business professionals might actually use AI to do.

\subsubsection{STEM}

\paragraph{AI Capabilities in STEM} Students described a two-way relationship between AI and STEM: \textbf{AI could be used to carry out STEM work, while STEM professionals could also build the technologies that make AI possible.} Students described AI as particularly useful for processing information and identifying patterns in STEM work.
A biology student described using AI to analyze \textit{`graphs and charts from conducted research''} and organize research results (S125), while another student envisioned AI analyzing engineering data to \textit{`predict failures''} and inform design decisions (S428). Students also identified more specialized uses, from performing \textit{`complicated calculations with ease''} (S22) to detecting cybersecurity threats (S107) and writing repetitive \textit{`lines of code''} (S189). At the same time, some students reversed this relationship and described STEM as the work behind AI itself. One student explained that computer scientists develop the \textit{`algorithms, data structures, and programming techniques''} behind AI, while computer engineers build the \textit{`GPUs, specialized chips, and embedded systems''} that allow AI to operate in robots, autonomous vehicles, and smart devices (S452). For these students, AI was therefore not simply another technology entering STEM: it was both something scientists and engineers could use to analyze experiments, detect failures, or write code, and something their future fields could themselves design and build.

\paragraph{AI Limitations in STEM} Students questioned AI's usefulness for STEM work that required going into the physical world to examine something or conduct an experiment rather than working with information already available on a computer. This distinction was particularly visible in plant and soil science. One student argued that a person studying plants and soil would \textit{`have to be there yourself to determine the plants and soil''} (S442), while another similarly emphasized having to \textit{`be there and learn the different techniques''} used in the field (S408). A student interested in experimental work made the same distinction, explaining that the field involved \textit{`mostly experiments and not a lot of typing''} and could require working \textit{`outside''} (S207). \textbf{Students saw AI as less useful when STEM work moved from analyzing information on a computer to physically examining plants or soil in the field or carrying out experiments themselves.}

\paragraph{Ethics of AI in STEM} Few ethical problems from AI use in STEM were mentioned by students. Even when describing specific AI applications in STEM, students rarely identified who might be affected or what could go wrong. One student questioned AI use in plant and soil science, stating that \textit{`you could use AI but people would recommend not to''} (S442), but attributed this to the practical need for in-person examination rather than an ethical concern. Another supported combining AI with marine biology, stating that \textit{`it will be good if they did have marine and AI together''}, without identifying potential concerns (S337). \textbf{Overall, students articulated more specific uses of AI in STEM  than their ethical consequences.}

\paragraph{Human--AI Collaboration in STEM} Students generally described AI as supporting specific tasks within STEM work while humans remained responsible for decisions. In biology, one student imagined a researcher analyzing graphs and measurements and using AI \textit{`for help or to check their answer''} (S108). Another described using AI to troubleshoot a device when its creator could not determine why the \textit{`contraption''} did \textit{`not work''} (S349). In computing, students described AI taking on repetitive tasks such as \textit{`writing lines of code''} (S189). This division of work was especially explicit in cybersecurity, where one student described using AI for \textit{`threat detection''} but emphasized that it was \textit{`meant to assist workers not replace them''} and that humans would still do \textit{``most of the work''} (S107). Across these examples, students positioned AI as a tool for checking, troubleshooting, automating, or detecting, while humans retained primary responsibility for the STEM work.

\begin{figure}[htbp]
  \centering
  \begin{tabular}{cc}
    \includegraphics[width=0.45\linewidth]{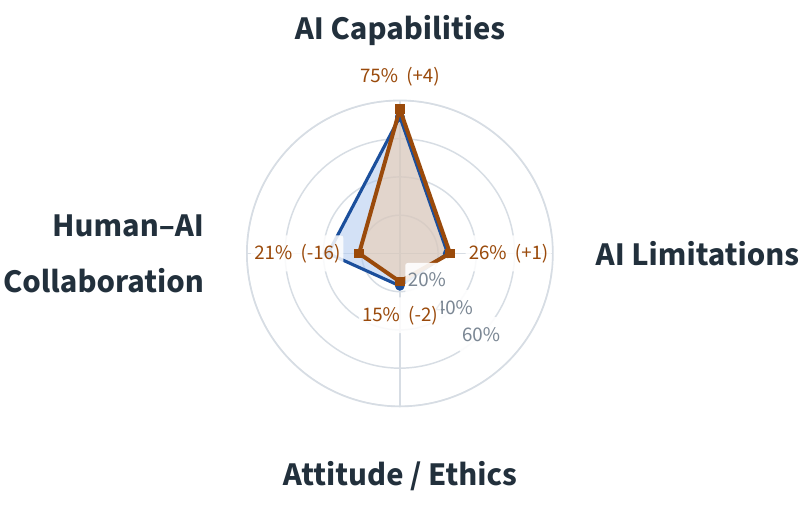} &
    \includegraphics[width=0.45\linewidth]{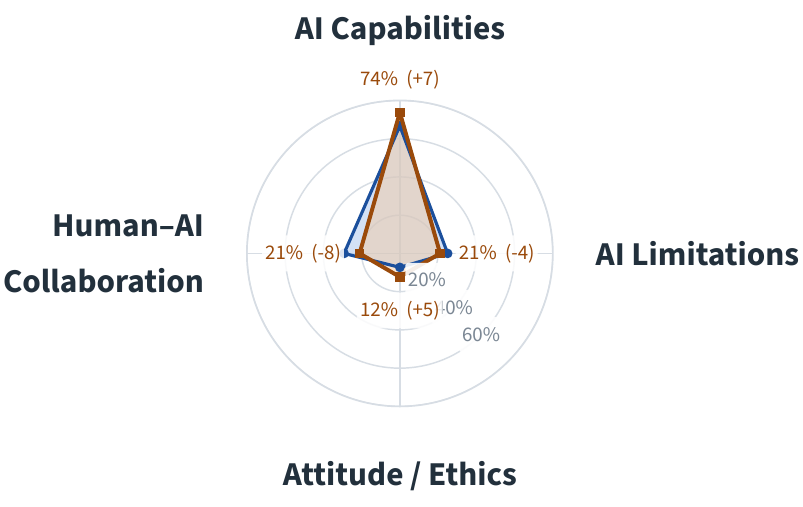} \\
    \small (a) Business ($n_{\text{pre}} = 112$, $n_{\text{post}} = 61$) &
    \small (b) STEM ($n_{\text{pre}} = 96$, $n_{\text{post}} = 57$) \\
  \end{tabular}
  \caption{Pre- and post-survey code profiles for Business and STEM (blue circles = pre-survey, orange squares = post-survey). Both fields demonstrate capability-dominant profiles with comparatively low proportions of limitation and ethical-stance codes. Axes are scaled identically to Figures~\ref{fig:radar_health_arts} and~\ref{fig:radar_remaining}.}
  \label{fig:radar_business_stem}
\end{figure}

\paragraph{Changes in Students' Understandings of AI in STEM} As shown in Figure~\ref{fig:radar_business_stem}(b), students considering STEM careers remained capability-focused at post-survey (73.7\%), with a smaller but visible share of limitation statements (21.1\%). Pre--post responses suggest that students reconsidered where and how AI might fit within STEM work, although these shifts did not occur in a single direction. In some cases, students moved from broad assumptions about whether AI belonged in a field toward identifying more specific applications. One student initially saw little need for AI in ophthalmology, reasoning that an ophthalmologist would rely on professional training to diagnose eye conditions, perform surgery, and treat vision problems. Later, when discussing biology, the same student identified a concrete role for AI in analyzing \textit{`graphs and charts from conducted research''} and organizing research results (S125). Similarly, another student initially saw AI as poorly suited to work involving \textit{`mostly experiments and not a lot of typing,''} particularly work conducted outside. In the post-response, the student instead pointed to machines that can be programmed to operate independently and \textit{`cars that can self-drive''} as examples of how AI could be used in science and technology (S207). Other students became less convinced of AI's relevance. One student initially imagined using AI to solve math and science problems or troubleshoot why a \textit{`contraption I made''} was not working, but later stated that AI was \textit{`not connected to what I want to do''} and that they did not \textit{`feel it beneficial''} (S358). These cases suggest that students were reconsidering its relevance in relation to particular STEM tasks and their own career interests.

\subsubsection{Public and Social Services and Social Sciences}

\paragraph{AI Capabilities in Public and Social Services} Students described AI as helping professionals identify community needs and risks, make decisions, and connect people with services. One student envisioned social workers using AI to analyze community data and \textit{`allocate resources more effectively''} (S64). In law enforcement, another described AI being used for \textit{`predictive policing, facial recognition, and data analysis''} to identify crime patterns (S8). Students also imagined AI helping people access services more directly. For example, AI could recognize when someone might need additional support and use \textit{``chatbots or online tools to answer questions''} (S335). Across these examples, AI could help identify where resources were needed, detect crime patterns, or connect people with information and assistance.

\paragraph{AI Limitations in Public and Social Services} Students saw AI as less useful when helping someone required understanding their situation, emotions, or circumstances rather than simply identifying a problem. In therapy, one student argued that AI could not understand experiences such as \textit{`depression and suicidal thoughts''} because it \textit{`isn't a human''} and lacks human feelings (S128). Another explained that AI might predict trends in \textit{`homelessness, poverty, or healthcare needs,''} but supporting people experiencing those conditions still requires \textit{`personal connection and nuanced decision-making''} (S335). Students also questioned whether AI-generated information could be trusted when it could affect someone's life. In criminal justice, one student cautioned that AI \textit{``might have mis-leading evidence''} (S132). These students distinguished between using AI to identify a problem and relying on it to understand the person experiencing that problem or decide what should happen to them.

\paragraph{Ethics of AI in Public and Social Services} Students raised ethical concerns when AI could affect how people were identified or treated by public institutions. Law enforcement provided the clearest example. One student described \textit{`predictive policing, facial recognition, and data analysis,''} but also raised \textit{`privacy issues,''} \textit{`biases in algorithmic decision-making,''} and the possibility of \textit{`wrongful profiling''} (S8). Students also questioned AI use in services involving vulnerable people. One argued that social services should consider both \textit{`evidence''} and \textit{`human emotions''} (S433), while another questioned whether AI without human feelings should be used in therapy with people experiencing depression or suicidal thoughts (S128). Their concerns centered on concrete consequences, such as someone being wrongfully profiled by a policing system or receiving support from a system that could not understand their emotional situation.

\paragraph{Human--AI Collaboration in Public and Social Services} Students described AI helping professionals organize information and identify possible needs, while people decided what to do and worked directly with individuals and families. Child Protective Services provided a clear example. One student described AI organizing case information, \textit{`flag[ging] patterns that might indicate risk,''} summarizing reports, and managing schedules so that \textit{`caseworkers have more time for direct support with families''} (S451). The same student emphasized that \textit{``AI cannot replace human judgment''}: AI might flag a family as potentially at risk, but a caseworker would still decide how to respond. At the community level, another student imagined AI identifying where needs existed and social workers deciding how

\begin{figure}[htbp]
  \centering
  \begin{tabular}{ccc}
    \includegraphics[width=0.30\linewidth]{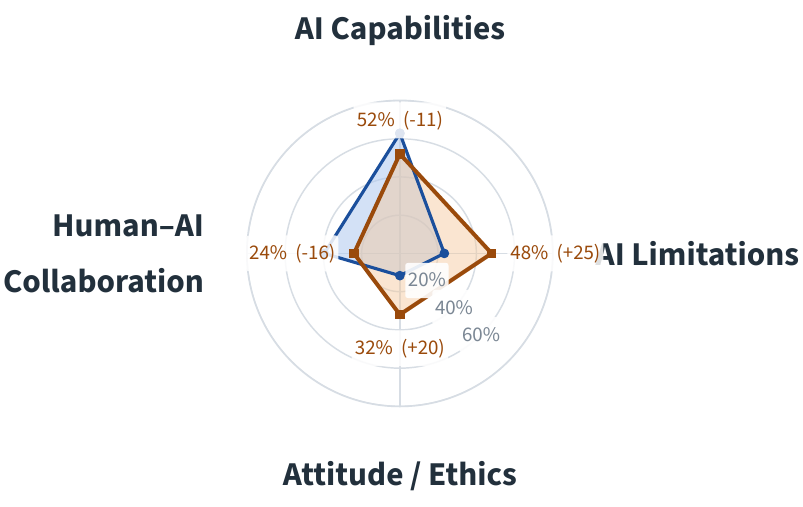} &
    \includegraphics[width=0.30\linewidth]{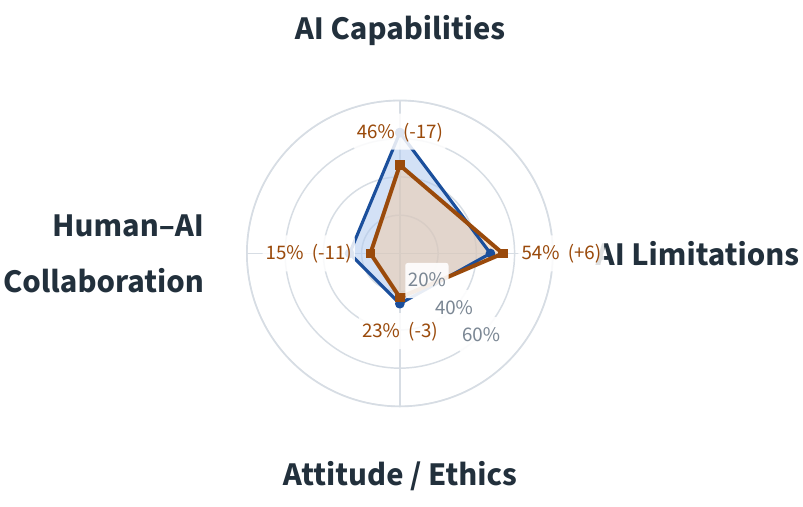} &
    \includegraphics[width=0.30\linewidth]{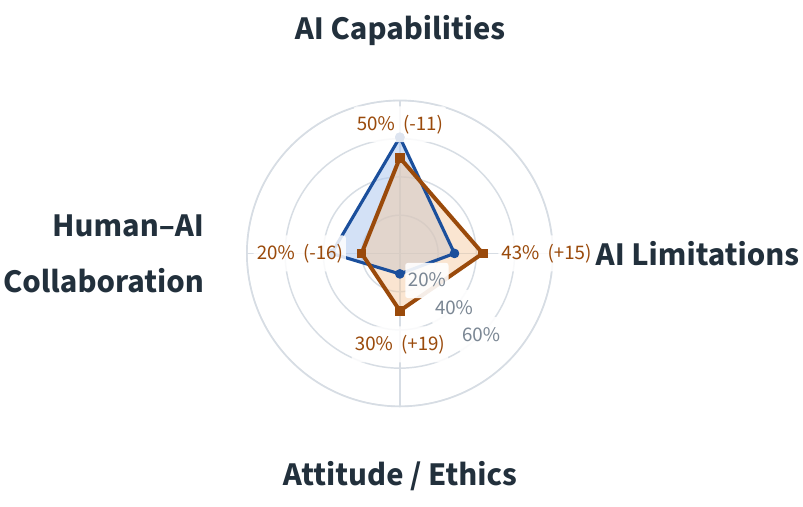} \\
    \small (a) Public/Social ($n_{\text{pre}} = 43$, $n_{\text{post}} = 25$) &
    \small (b) Social Sci ($n_{\text{pre}} = 19$, $n_{\text{post}} = 13$) &
    \small (c) Trades ($n_{\text{pre}} = 56$, $n_{\text{post}} = 30$) \\
  \end{tabular}
  \caption{Pre- and post-survey code profiles for Public/Social Services, Social Sciences, and Trades \& Personal Services (blue circles = pre-survey, orange squares = post-survey). All three fields have smaller post-survey analytical samples ($n_{\text{post}} \le 30$), making cell percentages less stable than in larger fields. These fields produced the highest proportions of limitation and ethical-stance codes.}
  \label{fig:radar_remaining}
\end{figure}

\subsection{Cross-Field Comparison}
\label{sec:cross_field_comparison}

Across fields, students' reasoning about AI split into two broad patterns. In Business (75.4\% capability, 26.2\% limitation, 14.8\% ethics), STEM (73.7\%, 21.1\%, 12.3\%), and Health (73.5\%, 33.8\%, 20.6\%), students mostly described what AI can do. Limitation and ethical-stance codes were relatively rare, though Health students set boundaries more often than Business or STEM students did.

In Social Sciences (46.2\% capability, 53.8\% limitation), Trades (50.0\%, 43.3\%), and Public and Social Services (52.0\%, 48.0\%), students were roughly as likely to describe what AI cannot or should not do as what it can. Ethical-stance codes were also highest in these fields (Social Sciences 23.1\%, Trades 30.0\%, Public/Social 32.0\%).

Arts sat between these two patterns. Capability statements still appeared in the majority of responses (65.0\%), but limitation (42.5\%) and ethical-stance codes (27.5\%) were both high. Among fields with larger samples, Arts produced the strongest attitudinal opposition to AI, rooted in concerns about authenticity and creative identity rather than practical task boundaries.

This split showed what students understood to be central to their intended profession. Fields where the core work involves processing, analysis, or efficiency produced profiles dominated by capability statements. Fields where the core work involves physical presence, human judgment, or creative expression produced profiles where limitations and ethical stances competed with or outweighed capabilities. The curriculum provided the same AI content to all students. What differed was what students knew, believed, and valued about their profession, and that shaped whether a given AI capability was seen as helpful, bounded, or threatening. 

\begin{figure*}[htbp]
  \centering
  \includegraphics[width=\linewidth]{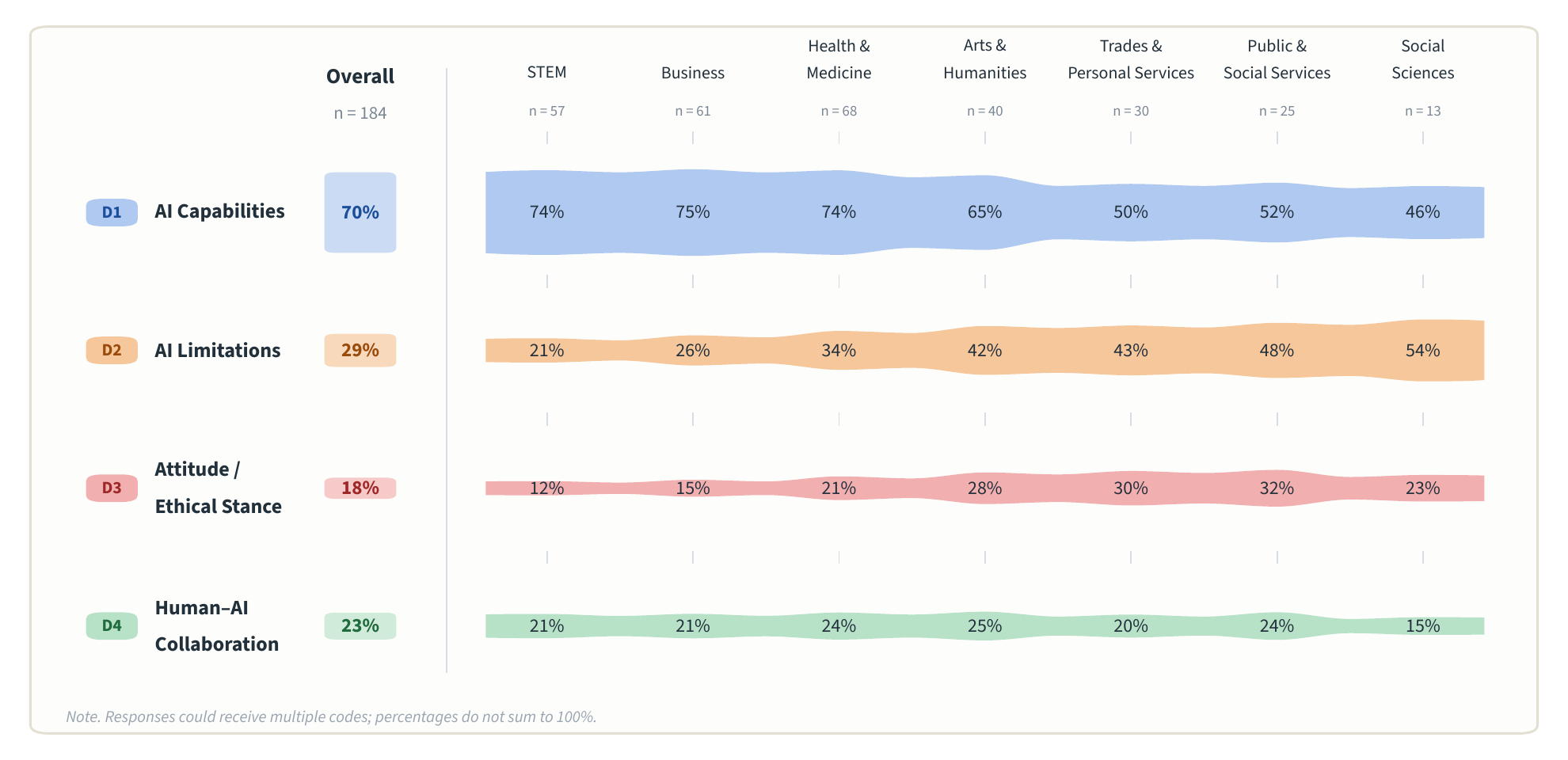}
  \caption{Distribution of qualitative codes across career fields at post-survey. Ribbon height is proportional to the percentage of responses coded for each dimension. All dimensions (D1--D4) were human-coded using the definitions in Table~\ref{tab:coding}. Respondents selecting multiple career fields appear in each applicable column. Responses could receive multiple codes; percentages do not sum to 100\%. Asterisks (*) denote cells with $n \le 30$.}
  \label{fig:field_ribbon}
\end{figure*}

Figure~\ref{fig:field_ribbon} summarizes the qualitative code distributions across all seven fields at post-survey, grouped by career domain. The two broad patterns described above are clearly visible in this distribution.

\section{Discussion}

Based on the quantitative and qualitative findings presented above, we discuss three central findings and their implications for AI literacy curriculum design. We then address limitations of the present study.

\subsection{Finding 1: Lower Perceived Relevance Need Not Mean Disengagement}
We argue that lower perceived AI--career connection should not automatically be treated as an undesirable outcome of AI education. STEM ratings declined after the module, while some students' written responses moved from broad judgments to specific uses and boundaries. We interpret these patterns as consistent with students reconsidering where AI fits in professional work. Although we cannot establish that this explains the rating decline or that students' views became more accurate, the findings highlight why relevance ratings alone provide an incomplete picture. AI literacy assessment should examine how students justify AI's role, not simply whether they rate it more highly.

This pattern aligns with prior findings that AI literacy interventions shift students from vague or inflated expectations toward more realistic views of AI~\cite{Martin2025,Zhang2023}. More broadly, this shift may reflect calibration phenomena documented in learning psychology: as novices gain initial domain exposure, unexamined certainty moderates as they encounter the actual constraints of the task~\cite{Ehrlinger2008,Kruger1999}. In science education, early drops in self-assessed certainty often accompany meaningful conceptual reorganization, reflecting what learning researchers describe as productive uncertainty or productive failure~\cite{Chinn1993,Kapur2016}. Hands-on engagement with text classification demonstrations and models in the learning platform showed students that AI models depend on structured data, manual feature extraction, and specific parameters. We interpret this shift as a move toward realism: the module disrupted blanket assumptions and replaced them with specific, field-by-field thinking. For curriculum designers, this suggests that a short-term decline in perceived relevance scores should not be interpreted as a failure of instruction. Rather, it may indicate that students are replacing vague excitement with grounded, field-specific understanding.

\paragraph{Implications for AI Literacy Curricula} Assessment instruments should distinguish between perceived relevance (which may appropriately decline as understanding sharpens) and quality of reasoning (which may simultaneously improve). Curricula that prioritize realistic appraisal over enthusiasm may better prepare students for responsible AI use.

\subsection{Finding 2: What Students Knew and Valued About Their Intended Profession Shaped How They Made Sense of AI}

A second central finding is that students evaluated AI not primarily in terms of its technical performance but in terms of its alignment with the core values of their intended professions. The same generative capability (producing text, images, or recommendations) was perceived as useful infrastructure by Business-interested students (75.4\% capability codes, 14.8\% ethical-stance codes), as a natural extension of practice by STEM-interested students (73.7\% capability codes), and as an authenticity threat by Arts-interested students (27.5\% ethical-stance codes, the highest among the larger-sample fields). Healthcare-interested students occupied a middle position, pairing high capability recognition (73.5\%) with substantial limitation awareness (33.8\%).

This finding extends prior work showing that students' AI perceptions are shaped by disciplinary context~\cite{Martin2025} and that AI literacy includes affective dimensions rather than isolated technical skills~\cite{Cheng2025,Chiu2024}. It also connects directly to vocational identity theory and the psychology of working, which show that adolescents define occupational goals through distinct values, labor protections, and social ideals~\cite{Blustein2019,Holland1997,Lent1994,Super1990}. Technology acceptance models similarly show that perceived usefulness is mediated by occupational role compatibility~\cite{Venkatesh2003}.

Our data suggest that secondary students apply these occupational filters prior to formal employment: they ask not ``What can AI do?'' but ``Does AI possess the qualities that matter in my field?'' When those qualities are efficiency and scale (Business), AI is welcomed. When they are emotional presence and clinical accountability (Health), AI is bounded. When they are personal expression, lived experience, and creative intentionality (Arts), AI is resisted~\cite{Epstein2020,Hertzmann2018,Rezwana2023}. A one-size-fits-all module that emphasizes AI's capabilities without addressing field-specific values may unintentionally alienate students whose professional identities conflict with automated execution.

\paragraph{Implications for AI Literacy Curricula} Cross-disciplinary AI education should be designed with explicit attention to the professional values of diverse learner populations. Modules should provide space for students to evaluate AI's role in their own intended field rather than presenting a single narrative about AI's universal relevance.

\begin{figure}[h]
  \centering
  \includegraphics[width=\linewidth]{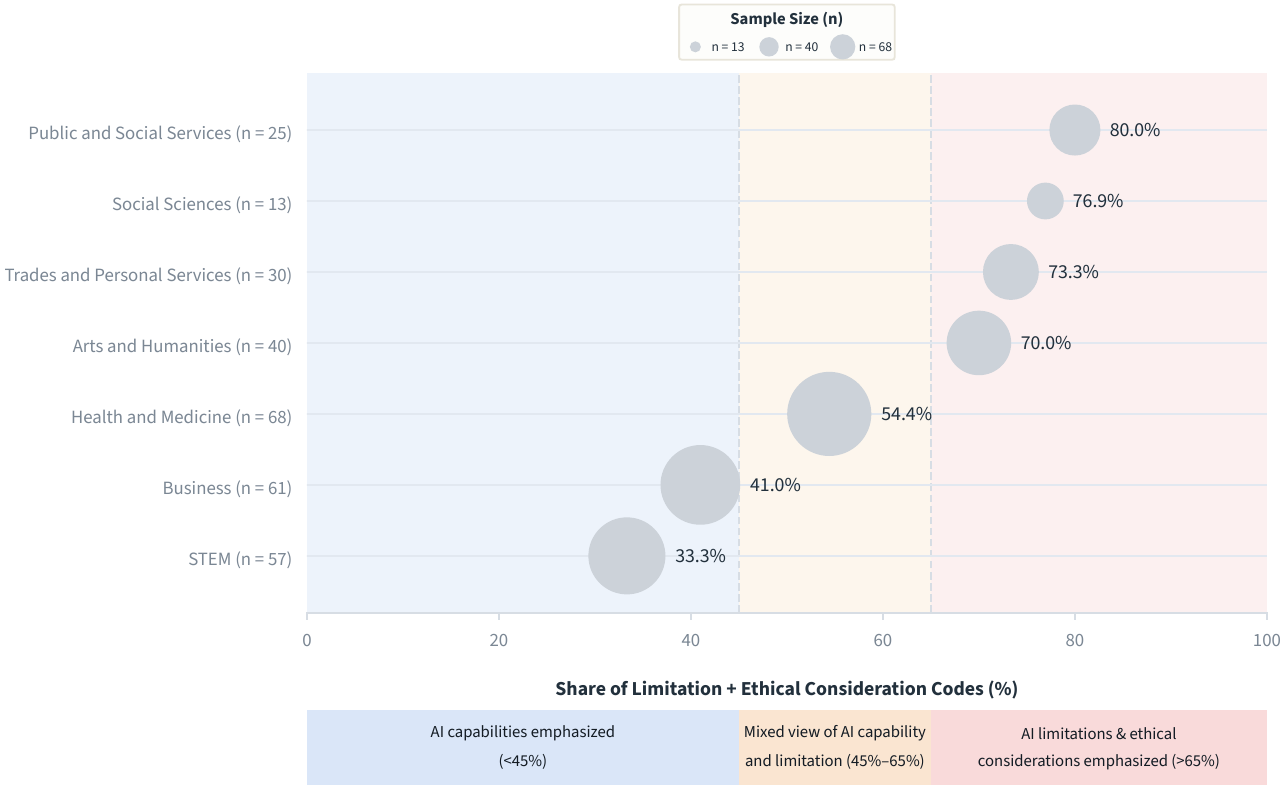}
  \caption{Career fields positioned by the combined rate of limitation and ethical-stance codes (post-survey). Each bubble's horizontal position shows the sum of limitation~(\%) and attitude/ethics~(\%) for that field; because a single response can receive both codes, values can exceed 100\%. Bubble area is proportional to sample size. STEM and Business fall below 45\% (capability-dominant); Health sits in the mixed zone (45--65\%); Arts, Trades, Social Sciences, and Public/Social Services exceed 65\%, reflecting higher rates of boundary-drawing and ethical concern. Asterisks (*) denote fields with $n \le 30$.}
  \Description{Horizontal diagram positioning career fields based on limitation and ethical codes.}
  \label{fig:reception_positioning}
\end{figure}

Figure~\ref{fig:reception_positioning} plots each field along a single axis combining limitation and ethical-stance codes, both of which reflect students drawing boundaries around AI's appropriate role. Fields cluster visibly: Business, STEM, and Health sit toward the left, while Arts, Trades, and Public/Social Services sit toward the right, echoing broader societal concerns regarding automated decision-making and systemic equity~\cite{Eubanks2018}.

\subsection{Finding 3: Students Drew Their Own Lines for Where AI Belongs}

A third finding is that students independently articulated boundaries for where AI does and does not belong within their intended professions of interest. These boundaries were not uniform. They reflected the specific form of expertise each field values most. Healthcare students drew the boundary at empathy and patient accountability. Arts students drew it at lived experience and creative intentionality. Trades students drew it at physical execution. Business and STEM students drew relatively few boundaries, perceiving AI as compatible with most professional tasks.

Importantly, these boundaries were not mere statements of AI's technical limitations. Students did not simply say ``AI cannot do X.'' They said ``AI should not do X'' or ``X requires something AI does not have.'' One Health student wrote, `\textit{`medicine leaves no room for little mistakes. Al also doesn't make connections with people. and lastly Al has no emotions so it has no clue how to brake bad news''} (S356). An Arts student declared, \textit{``there shouldn't be any AI in arts or humanities, art is a form of human expression based on thought, experiences, and feelings''} (S9). A Trades student argued, \textit{``Welding has to be done by Humans with pure skill and real hands. AI can't take the job of a welder because in welding this has to be done correctly and perfect''} (S446).

The distinction between ``AI cannot do this'' and ``AI should not do this'' indicates that students were engaging in ethical boundary-work regarding professional scope, a key component of AI literacy frameworks~\cite{Cheng2025,Long2020} as well as human--AI interaction guidelines that emphasize preserving human agency over automated execution~\cite{Amershi2019,Raisch2021}. In Health, this distinction reflects clinician trust literature, which emphasizes that diagnostic systems must remain subordinate to clinician accountability and patient relationships~\cite{Asan2020,Cabitza2017}. In Trades and Arts, student resistance reflects labor economics research on automation anxiety, where workers seek to preserve tasks requiring physical dexterity or original human authorship~\cite{Autor2015,Bessen2019,Frey2017,Hertzmann2018}.

Students were not passively absorbing technical facts; they were actively evaluating where automation threatened the core responsibilities of human workers. The fields that produced the highest limitation and ethical-stance codes (Arts at 42.5\% and 27.5\%; Trades at 43.3\% and 30.0\%) were also those where students most clearly articulated why human labor remains necessary.

\paragraph{Implications for AI Literacy Curricula} Curricula should treat students' stated boundaries not as misconceptions to be corrected but as starting points for reasoning through the ethics of human--AI collaboration. Activities that ask students to articulate and defend their boundaries, rather than simply listing AI's capabilities, may produce deeper engagement with questions about where AI belongs and why. Designing such activities around field-specific tensions (such as creative authorship for Arts students, patient accountability for Health students, or manual expertise for Trades students) anchors ethical reasoning in contexts students already care about.

\subsection{Limitations and Future Work}

Several limitations qualify the interpretation of these findings. First, the measures were developed for this study and were not previously validated. The Likert items provide a coarse indicator of perceived connection, and the open-ended prompt was not designed to systematically elicit all four coded dimensions. Second, the qualitative coding sample (292 pre, 184 post) represents a subset of the full participant pool, and not all fields received equal representation. Social Sciences ($n = 13$) and Public and Social Services ($n = 25$) produced sample sizes too small for reliable qualitative analysis. Third, while human--AI collaboration was coded as a binary presence/absence indicator, future work should capture more nuanced types of interaction (e.g., delegation vs.\ co-creation). Fourth, the study examines perceived relevance and the nature of students' reasoning rather than technical learning gains; we cannot claim that students' understandings of AI became more accurate, only that they became more differentiated. Finally, the pre--post design without a comparison group means we cannot rule out maturation, exposure to AI outside class, or other time-varying confounds.

\subsection{Future Work}

Three directions follow from these findings. First, future studies should develop validated instruments that separately measure perceived relevance and reasoning quality, allowing researchers to detect cases where one declines while the other improves. Second, future curricula should explore domain-tailored modules that address field-specific values and concerns---for example, modules on AI and creative authorship for Arts-interested students, or AI and patient autonomy for Health-interested students---and evaluate whether such tailoring supports deeper engagement compared with generic cross-disciplinary approaches. Third, longitudinal designs should examine whether the boundaries students articulate in secondary school persist, evolve, or dissolve as they enter professional training and encounter AI in authentic workplace contexts, building on established evidence that early adolescent career expectations strongly shape long-term occupational attainment~\cite{Tai2006}.

\section{Conclusion}

This study examined how students in grades 7--12 perceived AI's relevance to their future careers before and after participating in a cross-disciplinary AI literacy module. We found that most students rated AI as slightly less connected to their intended fields after the module, with STEM field being significant. This shift reflected movement away from blanket certainty of AI relevance, rather than toward rejection of AI. Students' open-ended responses revealed that they evaluated AI not based on what it can technically do, but based on whether its capabilities aligned with what they saw as most important in their chosen profession. The same AI capability was welcomed in Business, accepted as a given in STEM, carefully bounded in Health, and rejected in Arts. These findings suggest that effective AI literacy education must account for the professional values students bring into the classroom, not only the technical content delivered within it.
\bibliographystyle{ACM-Reference-Format}
\bibliography{references}

\end{document}